\PassOptionsToPackage{unicode}{hyperref}
\PassOptionsToPackage{hyphens}{url}
\PassOptionsToPackage{dvipsnames,svgnames,x11names}{xcolor}
\documentclass[
  12pt]{article}

\usepackage{amsmath,amssymb}
\usepackage{iftex}
\ifPDFTeX
  \usepackage[T1]{fontenc}
  \usepackage[utf8]{inputenc}
  \usepackage{textcomp} 
\else 
  \usepackage{unicode-math}
  \defaultfontfeatures{Scale=MatchLowercase}
  \defaultfontfeatures[\rmfamily]{Ligatures=TeX,Scale=1}
\fi
\usepackage{lmodern}
\ifPDFTeX\else  
\fi
\IfFileExists{upquote.sty}{\usepackage{upquote}}{}
\IfFileExists{microtype.sty}{
  \usepackage[]{microtype}
  \UseMicrotypeSet[protrusion]{basicmath} 
}{}
\makeatletter
\@ifundefined{KOMAClassName}{
  \IfFileExists{parskip.sty}{%
    \usepackage{parskip}
  }{
    \setlength{\parindent}{0pt}
    \setlength{\parskip}{6pt plus 2pt minus 1pt}}
}{
  \KOMAoptions{parskip=half}}
\makeatother
\usepackage{xcolor}
\makeatletter
\ifx\paragraph\undefined\else
  \let\oldparagraph\paragraph
  \renewcommand{\paragraph}{
    \@ifstar
      \xxxParagraphStar
      \xxxParagraphNoStar
  }
  \newcommand{\xxxParagraphStar}[1]{\oldparagraph*{#1}\mbox{}}
  \newcommand{\xxxParagraphNoStar}[1]{\oldparagraph{#1}\mbox{}}
\fi
\ifx\subparagraph\undefined\else
  \let\oldsubparagraph\subparagraph
  \renewcommand{\subparagraph}{
    \@ifstar
      \xxxSubParagraphStar
      \xxxSubParagraphNoStar
  }
  \newcommand{\xxxSubParagraphStar}[1]{\oldsubparagraph*{#1}\mbox{}}
  \newcommand{\xxxSubParagraphNoStar}[1]{\oldsubparagraph{#1}\mbox{}}
\fi
\makeatother

\usepackage{longtable,booktabs,array}
\usepackage{calc} 
\usepackage{etoolbox}
\makeatletter
\patchcmd\longtable{\par}{\if@noskipsec\mbox{}\fi\par}{}{}
\makeatother
\IfFileExists{footnotehyper.sty}{\usepackage{footnotehyper}}{\usepackage{footnote}}
\makesavenoteenv{longtable}
\usepackage{graphicx}
\makeatletter
\def\maxwidth{\ifdim\Gin@nat@width>\linewidth\linewidth\else\Gin@nat@width\fi}
\def\maxheight{\ifdim\Gin@nat@height>\textheight\textheight\else\Gin@nat@height\fi}
\makeatother
\setkeys{Gin}{width=\maxwidth,height=\maxheight,keepaspectratio}
\makeatletter
\def\fps@figure{htbp}
\makeatother

\makeatletter
\@ifpackageloaded{caption}{}{\usepackage{caption}}
\AtBeginDocument{%
\ifdefined\contentsname
  \renewcommand*\contentsname{Table of contents}
\else
  \newcommand\contentsname{Table of contents}
\fi
\ifdefined\listfigurename
  \renewcommand*\listfigurename{List of Figures}
\else
  \newcommand\listfigurename{List of Figures}
\fi
\ifdefined\listtablename
  \renewcommand*\listtablename{List of Tables}
\else
  \newcommand\listtablename{List of Tables}
\fi
\ifdefined\figurename
  \renewcommand*\figurename{Figure}
\else
  \newcommand\figurename{Figure}
\fi
\ifdefined\tablename
  \renewcommand*\tablename{Table}
\else
  \newcommand\tablename{Table}
\fi
}
\@ifpackageloaded{float}{}{\usepackage{float}}
\floatstyle{ruled}
\@ifundefined{c@chapter}{\newfloat{codelisting}{h}{lop}}{\newfloat{codelisting}{h}{lop}[chapter]}
\floatname{codelisting}{Listing}

\makeatother
\makeatletter
\@ifpackageloaded{caption}{}{\usepackage{caption}}
\@ifpackageloaded{subcaption}{}{\usepackage{subcaption}}
\makeatother

\ifLuaTeX
  \usepackage{selnolig}  
\fi
\usepackage[]{natbib}
\usepackage{bookmark}

\IfFileExists{xurl.sty}{\usepackage{xurl}}{} 
\hypersetup{
  pdftitle={Title},
  pdfauthor={Author 1; Author 2},
  pdfkeywords={3 to 6 keywords, that do not appear in the title},
  colorlinks=true,
  linkcolor={blue},
  filecolor={Maroon},
  citecolor={Blue},
  urlcolor={Blue},
  pdfcreator={LaTeX via pandoc}}

\newcommand{\anon}{1}

\usepackage{amsthm}
\newtheorem{theorem}{Theorem}

\newtheorem{corollary}{Corollary}
\theoremstyle{remark}
\newtheorem{remark}{Remark}
\theoremstyle{definition}

\usepackage{multirow}
\usepackage{subcaption}
\usepackage[percent]{overpic}
\newcommand{\figsubref}[2]{%
  \hyperref[#2]{\ref*{#1}(\subref*{#2})}%
}

\newcommand{\pr}{{\mathrm{Pr}}}

\newcommand{\X}{\boldsymbol{X}}
\newcommand{\bb}{\boldsymbol{\beta}}

\newcommand{\mbb}[1]{{#1}}

\allowdisplaybreaks
\def\T{{ \mathrm{\scriptscriptstyle T} }}

\graphicspath{{./figures/}}

\usepackage{xr}
\usepackage[normalem]{ulem}
\newcommand{\done}[1]{\textcolor{teal}{\sout{}}}

\begin{document}

\def\spacingset#1{\renewcommand{\baselinestretch}%
{#1}\small\normalsize} \spacingset{1}


\if1\anon
{
  \title{\bf Improving Survival Prediction with Heterogeneous Auxiliary Information: A Concordance-Based Transfer Approach}
  \author{Jingyi Hu and 
    Yu Gu\thanks{yugu@hku.hk}\\
    Department of Statistics and Actuarial Science, University of Hong Kong,\\Hong Kong}
    \date{}
  \maketitle
} \fi

\if0\anon
{
  \bigskip
  \bigskip
  \bigskip
  \begin{center}
    {\LARGE\bf Improving Survival Prediction with Heterogeneous Auxiliary Information: A Concordance-Based Transfer Approach}
\end{center}
  \medskip
} \fi

\bigskip
\begin{abstract}
Accurate survival prediction is challenging in studies with limited events. Incorporating auxiliary information from related studies or endpoints can improve prediction accuracy, but existing transfer learning methods are often limited by the restrictive assumption of similar source and target survival distributions. To address this limitation, we propose concordance-based survival transfer (CoST), a novel framework that leverages source survival rankings rather than distributional information. CoST incorporates a pairwise weighted hinge penalty into a flexible semiparametric transformation model for the target data, without requiring alignment of source and target models or access to individual-level source data. Efficient computation is achieved via reparameterization and Lagrange multipliers within a simple EM algorithm. We show that CoST can achieve a strictly lower concordance loss than the true-model and target-only benchmarks when source rankings are sufficiently informative and the borrowing strength is appropriately chosen. Extensive simulations and two TCGA applications involving cohort and endpoint transfer demonstrate favorable predictive performance of CoST relative to existing methods. These findings highlight the usefulness of transferring survival rankings even when source and target distributions differ substantially.
\end{abstract}

\noindent%
\vfill

\newpage
\spacingset{1.8} 

\section{Introduction}\label{sec-intro}

Accurate survival prediction is important for individualized risk assessment, disease prognosis, and clinical decision-making. However, real-world studies, particularly in cancer research, often have limited sample sizes, short follow-up periods, and low event rates, posing substantial challenges to accurate prediction. Related studies or auxiliary endpoints may provide valuable information for improving survival prediction in a target population. A central statistical challenge is how to leverage such information while accommodating heterogeneity between source and target distributions.

Various transfer learning methods have been developed to improve survival analysis by borrowing information across studies. Many approaches transfer information at the parameter level, often under assumptions of similarity between source and target model parameters \citep{li2016transfer,lizy2023accommodating,xie2024transfer,lu2025adaptive,pei2025transfer,lou2026two,lou2026AFT,liu2026coxmixture}. Despite these methodological advances, parameter sharing generally requires compatible model structures and aligned covariate sets across studies. Moreover, assumptions of similarity in baseline hazards or other infinite-dimensional nuisance parameters may be particularly restrictive under substantial population heterogeneity. Several methods also require individual-level source data, which may be inaccessible due to privacy restrictions or unavailable when external information is provided only through pretrained prediction models.

Other approaches have sought to relax some of these requirements. \citet{wang2022survmaximin} robustly aggregates study-specific Cox regression coefficients; \citet{wang2026incorporating} incorporates published risk scores through a partial-likelihood-based Kullback--Leibler penalty; and \citet{li2026adaptive} combines external summary information using fusion penalties and an unknown cross-study coefficient-cluster structure. These methods accommodate different forms of external information but primarily target Cox regression parameters rather than the full conditional survival function. More recently, \citet{gu2026prediction} and \citet{hu2026spotic} developed prediction-oriented transfer learning methods that relax these model restrictions by directly incorporating external survival probabilities into target estimation. Nevertheless, these methods still rely on similarity between source and target survival probabilities, an assumption that may be violated under substantial distributional heterogeneity.

When the underlying similarity assumptions fail, existing approaches that encourage agreement in model parameters or survival probabilities may offer limited improvements over target-only estimation. However, differences in survival distributions do not necessarily imply that source information lacks transferable prognostic value. A source predictor may be poorly calibrated in the target population while still preserving informative relative survival rankings. As illustrated in Section~\ref{sec-moti}, such ranking information may remain useful even when source and target survival distributions differ substantially. This motivates a weaker form of information borrowing that focuses on the relative ordering of predicted survival probabilities rather than their numerical agreement.

To this end, we propose Concordance-based Survival Transfer (CoST), a robust framework that incorporates source rankings into target survival estimation. Given a covariate-specific survival predictor obtained from a source study, we construct a weighted concordance-based penalty that encourages agreement between source and target survival rankings. The penalty employs a hinge loss to facilitate optimization and assigns greater weights to pairs with more distinct source predictions, thereby emphasizing potentially more reliable ranking information. We incorporate this penalty into the target likelihood under a broad class of semiparametric transformation models. Consequently, CoST does not require individual-level source data or common model specifications across studies, and can accommodate a wide range of source predictors developed using conventional survival models, machine learning methods, or pretrained AI-based prediction models. 

To address the resulting nonsmooth optimization problem, we develop an efficient EM algorithm based on auxiliary parameterization and Lagrange multipliers. We further establish asymptotic properties of CoST under both strong- and limited-borrowing regimes. In particular, we derive upper bounds on the population concordance-loss gap and identify sufficient conditions under which CoST achieves a strictly lower concordance loss than both the true-model and target-only benchmarks. Extensive simulation studies and two applications to The Cancer Genome Atlas (TCGA), involving cohort transfer and endpoint transfer, demonstrate the satisfactory performance of CoST in improving survival prediction across various settings with substantial source-target heterogeneity.

\section{Motivation}\label{sec-moti}

We consider two TCGA applications that motivate borrowing auxiliary prognostic information for improved survival prediction. The first involves predicting overall survival (OS) in patients with kidney renal papillary cell carcinoma (TCGA-KIRP) using a larger cohort of patients with kidney renal clear cell carcinoma (TCGA-KIRC). The second involves predicting OS in patients with skin cutaneous melanoma (TCGA-SKCM) using progression-free interval (PFI) as an auxiliary endpoint. In both settings, the target outcome has relatively few observed events, whereas the source provides more abundant prognostic information. 

\begin{figure}[ht]
    \centering
    \begin{minipage}{0.48\textwidth}
        \centering
        \phantomsubcaption
        \label{fig:km-kirpkirc}
        \begin{overpic}[width=\textwidth]{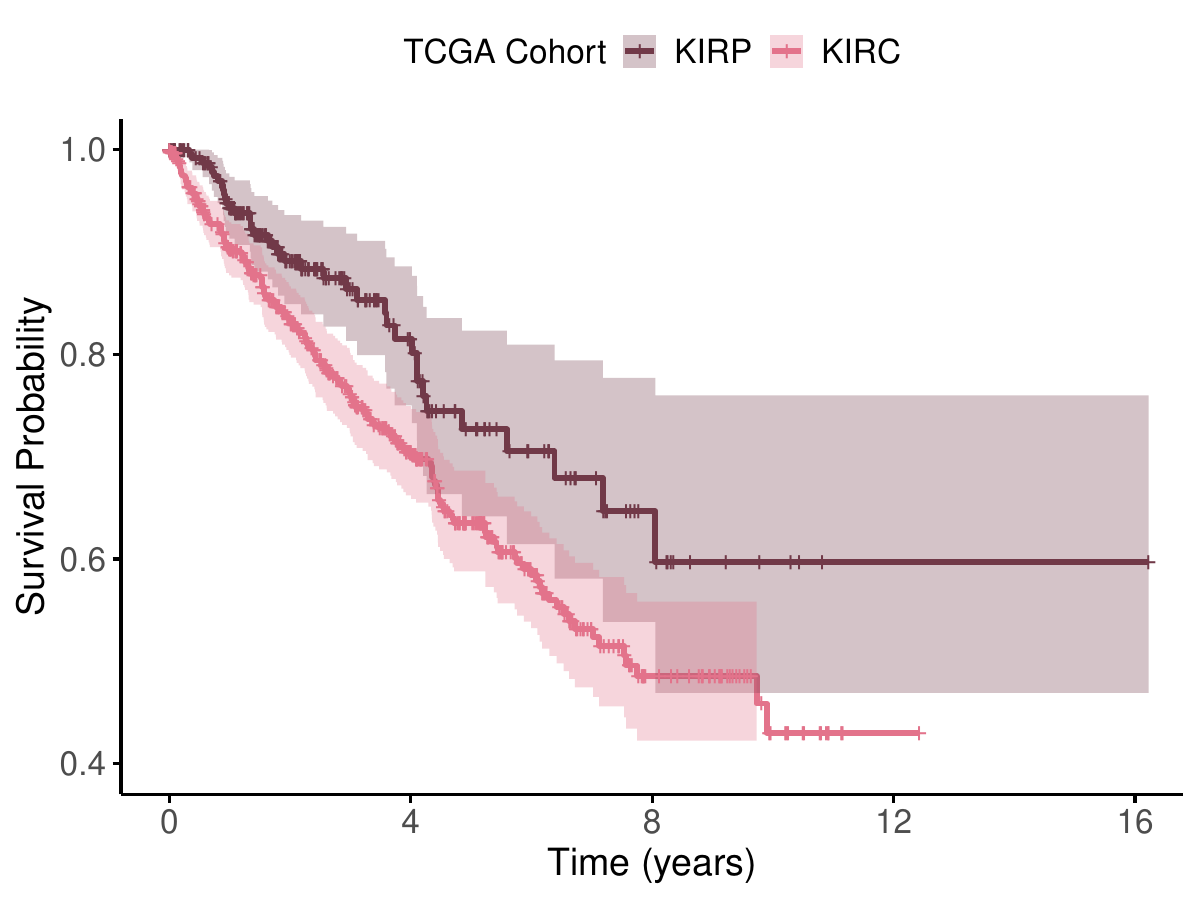}
            \put(3,70){\textbf{(a)}}
        \end{overpic}
    \end{minipage}
    \hfill
    \begin{minipage}{0.48\textwidth}
        \centering
        \phantomsubcaption
        \label{fig:km-skcm}
        \begin{overpic}[width=\textwidth]{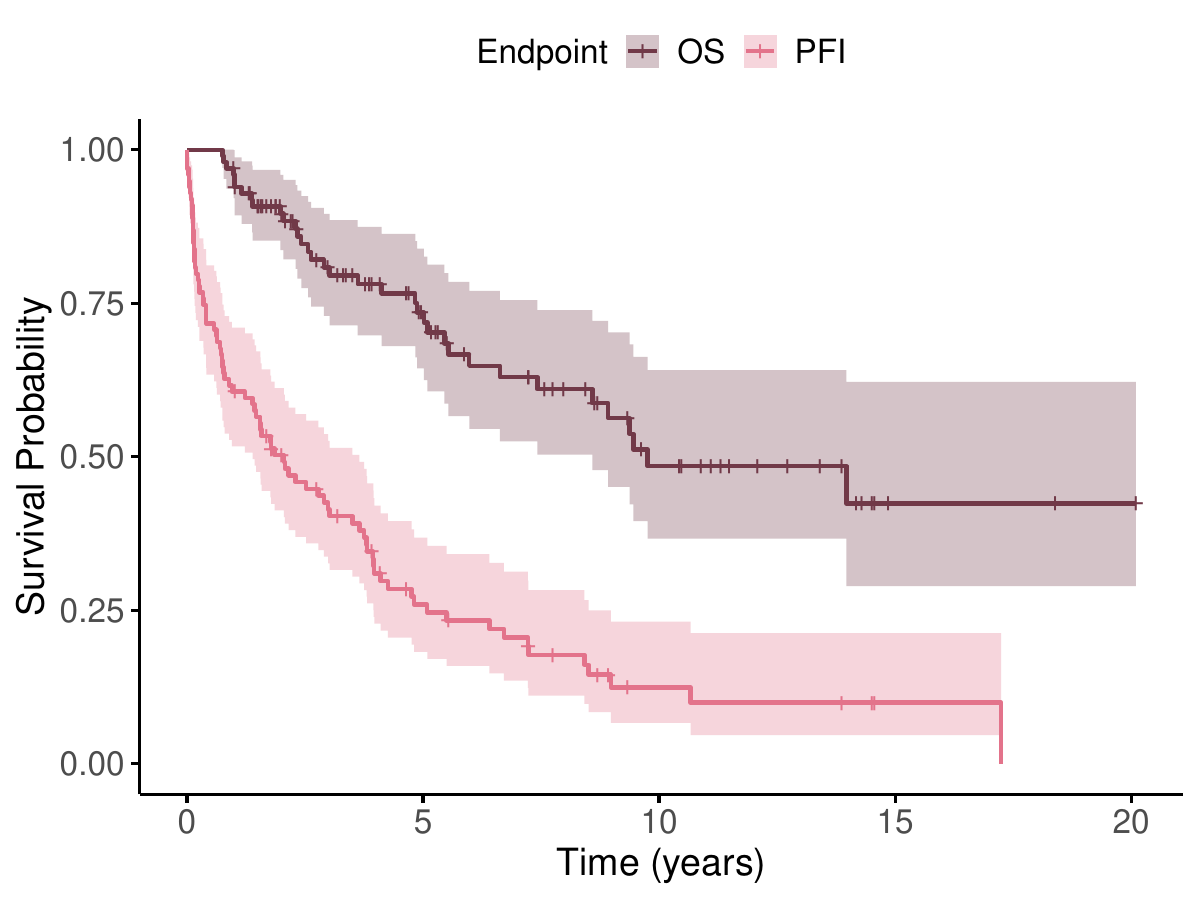}
            \put(3,70){\textbf{(b)}}
        \end{overpic}
    \end{minipage}
    \caption{Kaplan–Meier estimators of (a) overall survival in TCGA-KIRP and TCGA-KIRC and (b) overall survival and progression-free interval in TCGA-SKCM.}
    \label{fig:km}
\end{figure}

However, differences in cancer subtypes or clinical endpoints can lead to substantial discrepancies in survival distributions. Figure~\ref{fig:km} presents the Kaplan--Meier survival curves for the two applications. In the cohort transfer setting, the OS distributions differ between TCGA-KIRP and TCGA-KIRC, particularly later in follow-up. In the endpoint transfer setting, OS and PFI show substantially different survival distributions. These discrepancies highlight the potential limitations of directly transferring source model parameters or survival probabilities to the target population.

Nevertheless, distinct survival distributions do not necessarily preclude the transferability of prognostic rankings. For example, risk factors associated with poor survival in one cancer subtype may remain prognostic in another, while patients experiencing earlier disease progression may also tend to have shorter OS. Thus, relative survival rankings may remain informative even when absolute survival probabilities differ substantially.

To explore the transferability of survival rankings, we compare pairwise rankings produced by the source predictor with those from the target-only estimator. Let $\check S_i$ and $\hat S_i^{\mathrm{tar}}$ denote the source and target-only predicted survival probabilities, respectively, for target subject $i$ at its observation time. A pair $(i,j)$ is classified as concordant if $(\check S_i-\check S_j)(\hat S_i^{\mathrm{tar}}-\hat S_j^{\mathrm{tar}})>0$ and discordant if this product is negative. We group pairs according to the magnitude of the source prediction difference $|\check S_i-\check S_j|$ and calculate the proportion of concordant pairs within each group.

\begin{figure}[ht]
    \centering
    \begin{minipage}{0.48\textwidth}
        \centering
        \phantomsubcaption
        \label{fig:con-kirp}
        \begin{overpic}[width=\textwidth]{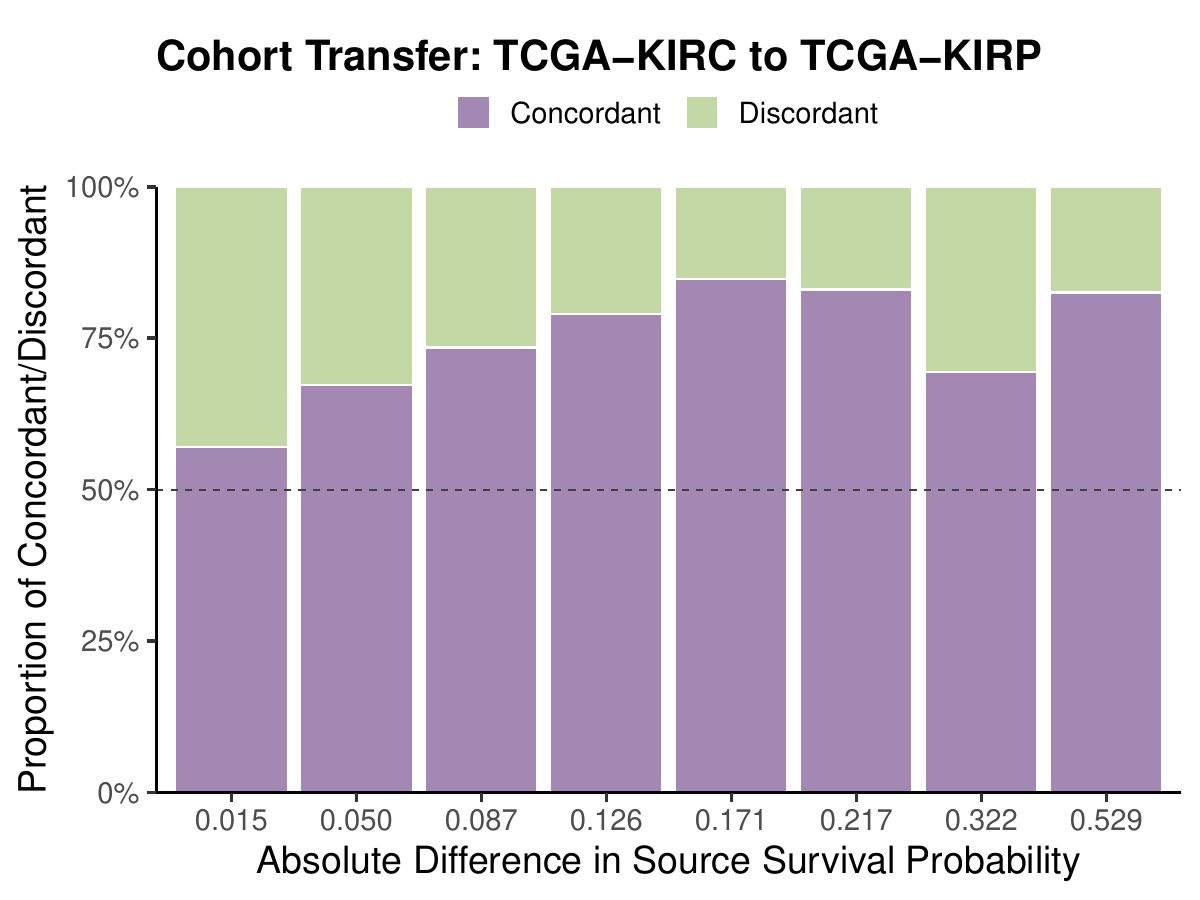}
            \put(3,69){\textbf{\footnotesize (a)}}
        \end{overpic}
    \end{minipage}
    \hfill
    \begin{minipage}{0.48\textwidth}
        \centering
        \phantomsubcaption
        \label{fig:con-skcm}
        \begin{overpic}[width=\textwidth]{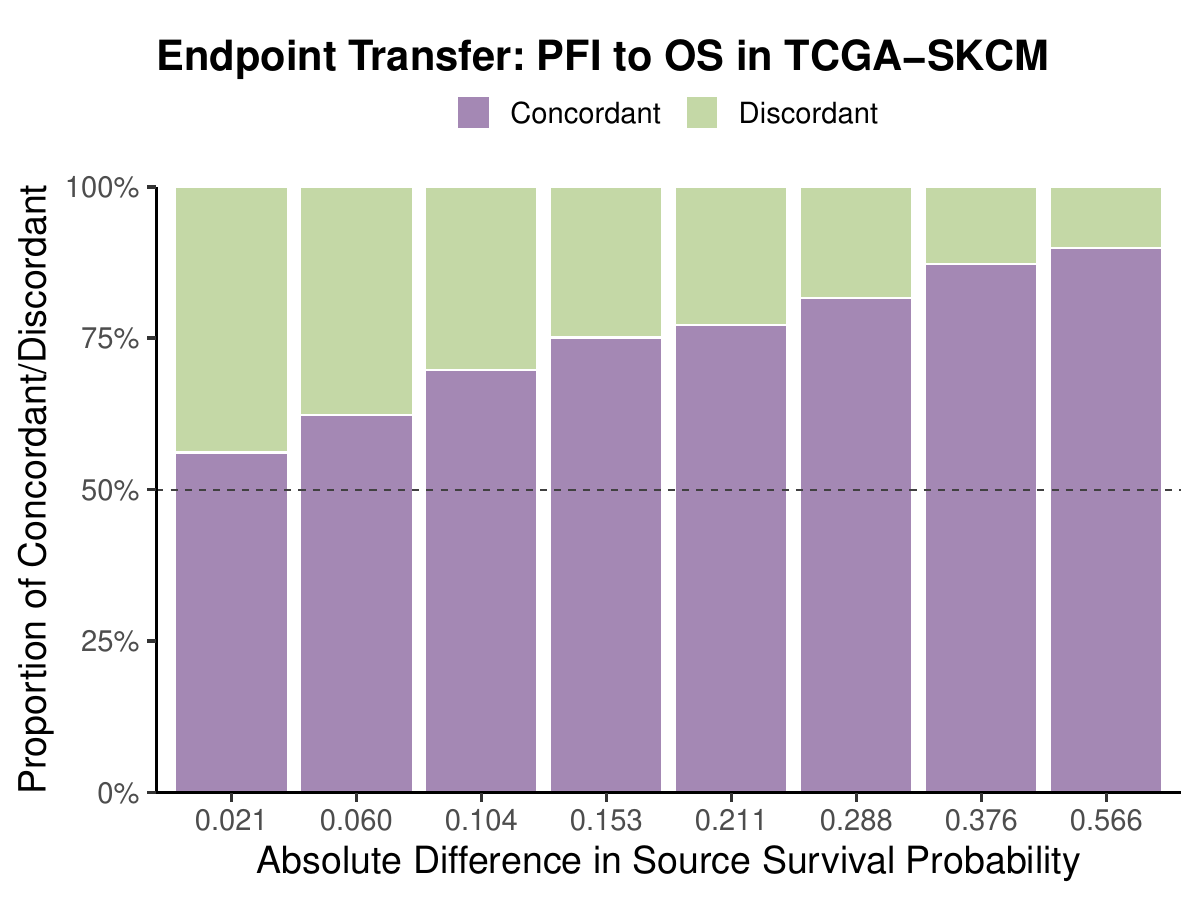}
            \put(3,69){\textbf{\footnotesize (b)}}
        \end{overpic}
    \end{minipage}
    \caption{Pairwise ranking concordance between the source and target-only predictors. Pairs are grouped by the absolute differences in their source-predicted survival probabilities, with horizontal-axis labels indicating the median difference within each group.}
    \label{fig:concordance}
\end{figure}

Figure~\ref{fig:concordance} presents the results for both applications. The concordance proportions exceed the 50\% reference level across all groups and generally increase with the separation between source predictions. These exploratory findings suggest that the source predictors retain useful ranking information despite differences in survival distributions. They also motivate assigning larger weights to pairs with more distinct source predictions, as such pairs tend to provide more reliable ranking information. 

Motivated by these exploratory findings, we develop a concordance-based survival transfer framework in the following section. Through empirical and theoretical analyses, we aim to address two key questions:
\begin{enumerate}
    \item Can borrowing auxiliary ranking information improve survival prediction accuracy compared with target-only estimation and existing transfer learning methods that require stronger source-target similarity assumptions?
    \item How do the accuracy and stability of concordance-based transfer depend on the strength of information borrowing and the degree of source-target ranking agreement?
\end{enumerate}

\section{Methods}\label{sec-meth}
\subsection{Transformation Models for the Target Study}\label{subsec-model}
We model the target data using a semiparametric transformation model. Let $T$ denote the event time of interest and $\X(\cdot)$ denote a potentially time-dependent $p$-dimensional covariate process. Under semiparametric transformation models, the conditional cumulative hazard function for $T$ given $\X(\cdot)$ takes the form
$$\Lambda(t|\X)=G\left[\int_0^t \exp\{\bb^\T \X(s)\}d\Lambda(s)\right],$$
where $\bb$ is a $p$-dimensional vector of unknown regression parameters, $\Lambda(\cdot)$ is an unknown increasing function with $\Lambda(0) = 0$, and $G(\cdot)$ is a prespecified strictly increasing transformation function. We specify $G(\cdot)$ through the frailty-induced log-Laplace transformation
\begin{equation*}
    G(x) = -\log \int_0^{\infty} \exp(-xz)f(z)dz,
\end{equation*}
where $f(z)$ is the density function of a nonnegative frailty variable $z$. A gamma frailty with mean one and variance $r>0$ gives the logarithmic transformation $G(x) = r^{-1}\log(1+rx)$, which includes the proportional odds model at $r=1$ and can be extended to include the Cox proportional hazards model by letting $G(x) = x$ when $r=0$. It therefore allows the target data to determine whether a proportional hazards or a more general transformation model provides an adequate description.

Let $C$ denote the censoring time, and assume that $C$ and $T$ are conditionally independent given $\X(\cdot)$. For $n$ independent target subjects, the observed data consist of $\{Y_i,\Delta_i,\X_i(t): t\in [0,\tau], i = 1,...,n\}$, where $Y_i = \min (T_i,C_i)$, $\Delta_i = I(T_i \le C_i)$ and $\tau$ is the end time of the target study. Under the above frailty-induced transformation, the likelihood function involving $(\bb,\Lambda)$ is
$$L_n(\bb, \Lambda) = \prod_{i=1}^n \int_0^\infty   \exp\left\{ -z_i 
 \int_0^{Y_i} e^{\bb^\T\X_i(s)}d\Lambda(s) \right\} \left\{ z_i\Lambda'(Y_i) e^{\bb^\T\X_i(Y_i)} \right\}^{\Delta_i} 
f(z_i) dz_i,$$
where $\Lambda'(t)$ denotes the first-order derivative of $\Lambda$ at $t$.

\subsection{Concordance-Based Survival Transfer (CoST)}\label{subsec-obj}
Let $\check S(t|\X)$ denote an arbitrary covariate-specific survival predictor obtained from the source study, whose input covariates can be constructed from but need not coincide with those in the target study. Although distributional differences may compromise the calibration of $\check S$ in the target population, the source predictor may still reliably rank target subjects by their survival risks. We therefore propose a concordance-based penalty to leverage this ranking information.

Specifically, let $S(t|\X;\bb,\Lambda) = \exp\{-G[\int_0^t e^{\bb^\T\X(s)}d\Lambda(s)]\}$ denote the survival function under the target model. 
Consider $m\ge2$ pseudo-subjects with observation times and covariates $(\tilde Y_i,\tilde\X_i)$ (for $i=1,\dots,m$), which are independent and identically distributed copies of $(Y,\X)$ from the target population. Let $S_i=S(\tilde Y_i|\tilde\X_i;\bb,\Lambda)$ and $\check S_i=\check S(\tilde Y_i|\tilde\X_i)$ denote the target-model and source-predicted survival probabilities, respectively. Since concordance between the two predictors for a pair $(i,j)$ corresponds to $(\check S_i-\check S_j)(S_i-S_j)>0$, we introduce the following pairwise weighted, concordance-based hinge penalty:
$$h_m(\bb, \Lambda) = \frac{2}{m(m-1)}\sum_{1\le i < j\le m} v(|\check{S}_i - \check{S}_j|) \left\{1 - \operatorname{sign} (\check{S}_i - \check{S}_j)(R_j - R_i) \right\}_+,
$$
where $v(\cdot)$ is a prespecified increasing function that determines the pair weights and satisfies $v(0) = 0$, $\operatorname{sign}(x) = 1$ if $x>0$, 0 if $x=0$, and $-1$ otherwise, $x_+=\max(x,0)$, and $R_i=\int_0^{\tilde Y_i} e^{\bb^\T \tilde{\X}_i(s)}d\Lambda(s)$. Let $\ell_n(\bb,\Lambda) = \log L_n(\bb,\Lambda)$ denote the log-likelihood function for the target study. We incorporate $h_m(\bb,\Lambda)$ into the objective and estimate $(\bb, \Lambda)$ by  
\begin{equation}\label{eq:obj}
    (\hat \bb, \hat \Lambda) = \arg \min_{(\bb, \Lambda)} -n^{-1}\ell_n(\bb, \Lambda)+\xi_n h_m(\bb, \Lambda),
\end{equation} 
where $\xi_n\geq0$ is a tuning parameter that controls the strength of information borrowing. 
Finally, we estimate the covariate-specific survival function for the target population by $\hat S(t|\X)  = S(t|\X;\hat \bb, \hat \Lambda)$.

\begin{remark}
    We use the hinge loss as a continuous, convex surrogate in the pairwise ranking margins for the $0$--$1$ concordance loss, thereby facilitating optimization.
    The pair weights $v(|\check S_i-\check S_j|)$ reflect confidence in the source rankings, with the condition $v(0) = 0$ imposed because pairs with tied source predictions provide no directional ranking information. As illustrated in Figure~\ref{fig:concordance}, pairs with more distinct source predictions tend to achieve higher ranking concordance, whereas nearly tied predictions may yield unreliable rankings. This motivates the simple weighting choice $v(x)=x$. In practice, we may also set $m=n$ and $(\tilde Y_i,\tilde\X_i)=(Y_i,\X_i)$ for $i=1,\dots,n$, to avoid the need for generating additional pseudo-subjects. The tuning parameter $\xi_n$ can be selected by cross-validation. We adopt these choices throughout our numerical studies.
\end{remark}

\subsection{Computational Algorithm}\label{subsec-computation}
When $\xi_n=0$, $(\hat \bb, \hat \Lambda)$ reduces to the target-only estimator, which can be obtained using nonparametric maximum likelihood or sieve estimation approaches \citep{zeng2007,shen1998propotional}. When $\xi_n>0$, however, direct optimization is challenging as the objective combines a nonconvex negative log-likelihood with a nonsmooth hinge penalty and requires jointly updating all model parameters. We therefore develop a tailored optimization procedure.

We adopt the nonparametric maximum likelihood approach, under which $\Lambda$ is treated as a step function with nonnegative jumps at failure times. Specifically, let $u_1<u_2<\cdots<u_L$ denote the ordered sequence of distinct failure times and $\lambda_l$ the jump size of $\Lambda$ at $u_l$, for $l=1,\ldots,L$. We then use a penalized EM algorithm to minimize the objective function \eqref{eq:obj}, where the frailty $z_i$ is regarded as missing data. The complete-data log-likelihood is 
\begin{equation*}
    \sum_{i=1}^n \Bigg\{ 
     \sum_{l: u_l \leq Y_i} -\lambda_l z_i e^{\bb^\T \X_i(u_l)} 
    + \Delta_i 
    \left[ 
    \log \Lambda\{Y_i\} + \bb^\T \X_i(Y_i) +\log z_i
    \right]
    +\log f(z_i) 
\Bigg\}.
\end{equation*}

A major computational challenge during the M-step is that, unlike in the unpenalized case, the score equations for $\lambda_l$ do not admit explicit solutions. To overcome this difficulty, we introduce auxiliary parameters $r_{ij} =R_i-R_j \,(1 \le i < j \le m)$ and recast the M-step as a constrained minimization problem. 
For notational simplicity, define $w_{ij} = v(|\check{S}_i - \check{S}_j|)$ and $\epsilon_{ij} = \operatorname{sign}(\check{S}_i - \check{S}_j)$.
Introducing Lagrange multipliers for the equality constraints, we obtain the following Lagrangian: 
\begin{equation}
\label{eq:obj-M}
\begin{split}
 \sum_{i=1}^n \big\{ 
     \sum_{l: u_l \leq Y_i} \lambda_l \hat{E}(z_i) e^{\bb^\T \X_i(u_l)} 
    - \Delta_i [ \log \Lambda\{Y_i\} + \bb^\T \X_i(Y_i) ] 
\big\} \\ + \frac{2n\xi_n}{m(m-1)}\sum_{ 1 \le i < j \le m} w_{ij} ( 1 + \epsilon_{ij} r_{ij} )_+ \\
 + \sum_{ 1 \le i < j \le m} \eta_{ij} \big\{ 
    \sum_{l: u_l \leq \tilde{Y}_i} \lambda_l e^{\bb^\T \tilde{\X}_i(u_l)} 
    - \sum_{l: u_l \leq \tilde{Y}_j} \lambda_l e^{\bb^\T \tilde{\X}_j(u_l)} 
    - r_{ij} 
\big\},
\end{split}
\end{equation}
where $\eta_{ij}$ $(1 \le i < j \le m)$ are Lagrange multipliers, $\hat{E}(\cdot)$ denotes the conditional expectation given the observed data, and $\Lambda\{t\}$ denotes the jump size of $\Lambda$ at time $t$. This formulation allows each $\lambda_l$ to be updated explicitly by 
\begin{equation}
\label{eq:lambda}
    \lambda_l=\frac{\sum_{i=1}^n \Delta_i I\{Y_i = u_l\}}
    {S^{(0)}(u_l;\bb,\eta)
    },
\end{equation}
where 
\begin{equation*}
\begin{split}
    S^{(0)}(u;\bb,\eta) = & \sum_{i=1}^n I\{Y_i \ge u\}\hat{E}(z_i)e^{\bb^\T \X_i(u)}\\
    & +  \sum_{1 \leq i < j \leq m} \eta_{ij} \left\{ 
    I\{\tilde{Y}_i \ge u\}  e^{\bb^\T \tilde{\X}_i(u)} 
    - I\{\tilde{Y}_j \ge u\}  e^{\bb^\T \tilde{\X}_j(u)} \right\}.
\end{split}
\end{equation*}
After incorporating \eqref{eq:lambda} into \eqref{eq:obj-M}, we update $\bb$ by solving the following equation using the one-step Newton--Raphson method:
\begin{equation*}
    \sum_{i=1}^n \Delta_i \left[
    \frac{\boldsymbol{S}^{(1)}(Y_i;\bb,\eta)}
    {S^{(0)}(Y_i;\bb,\eta)}-\X_i(Y_i)\right]=\boldsymbol{0},
\end{equation*}
where $\boldsymbol{S}^{(1)}(u;\bb,\eta)=\partial S^{(0)}(u;\bb,\eta)/\partial \bb $.
The auxiliary parameters and Lagrange multipliers are subsequently updated by
\begin{gather*}
    r_{ij} = \sum_{l: u_l \leq \tilde{Y}_i} \lambda_l e^{\bb^\T \tilde{\X}_i(u_l)} - \sum_{l: u_l \leq \tilde{Y}_j} \lambda_l e^{\bb^\T \tilde{\X}_j(u_l)}, \\
    \eta_{ij} = 2n\xi_nm^{-1}(m-1)^{-1} w_{ij}\epsilon_{ij}I\{1+\epsilon_{ij}r_{ij}>0\}.
\end{gather*}

In the E-step, let $\tilde{\Lambda}_i=\sum_{l: u_l \leq Y_i} \lambda_l \exp\{\bb^\T \X_i(u_l)\}$. The posterior density of $z_i$ given the observed data is proportional to $\exp(-z_i \tilde{\Lambda}_i)
z_i^{\Delta_i}f(z_i)$. It follows that 
\begin{equation*}
    \hat{E}(z_i)=G'(\tilde{\Lambda}_i)-\Delta_i\frac{G''(\tilde{\Lambda}_i)}{G'(\tilde{\Lambda}_i)}.
\end{equation*}
 Under the logarithmic transformation models introduced in Section \ref{subsec-model}, the above expression simplifies to $\hat{E}(z_i)=(1+\Delta_i r)/(1+r \tilde{\Lambda}_i)$.
 
A key advantage of our computational algorithm is that introducing the auxiliary parameters $r_{ij}$ and Lagrange multipliers removes the explicit hinge-loss terms from the update equations for $\bb$ and $\lambda_l$. Consequently, the high-dimensional parameters $\lambda_l$ retain explicit closed-form updates, and $\bb$ can be updated using a standard Newton--Raphson step. Thus, the algorithm avoids direct optimization of the high-dimensional, nonsmooth objective function and substantially simplifies the computation.

\section{Asymptotic Theory}\label{sec-theory}
We now study the asymptotic properties of the proposed estimator in terms of population concordance loss, under the regularity conditions stated in Section \ref{subsec-condition} of the Supplementary Material. 
Let $\mbb Q$ denote the expectation over two independent copies of $(\tilde Y,\tilde\X)$ from the target population. The population counterpart of the concordance-based penalty $h_m(\bb,\Lambda)$ is $\mbb Q\phi(\bb,\Lambda)$, where
$$
\phi(\bb,\Lambda)=w_{ij}\left\{1-\operatorname{sign}(\check S_i-\check S_j)(R_j-R_i)\right\}_+.
$$
Let $S_0(t|\X) = S(t|\X;\bb_0,\Lambda_0)$ denote the true survival function for the target population. To evaluate concordance loss relative to the true target rankings, we define
$$ \phi_0 (\bb,\Lambda) = w_{ij}\left\{1 - \operatorname{sign} (S_{0i} - S_{0j})(R_j - R_i) \right\}_+,$$
where $S_{0i} = S_0(\tilde Y_i|\tilde \X_i)$ and $S_{0j} = S_0(\tilde Y_j|\tilde \X_j)$.
Our primary theoretical interest lies in comparing the population concordance loss $\mbb Q\phi_0(\hat\bb,\hat\Lambda)$ with the corresponding losses at the true parameters $(\bb_0,\Lambda_0)$ and the target-only estimator $(\hat\bb^{\mathrm{tar}},\hat\Lambda^{\mathrm{tar}})$. 

Assume that the source predictor $\check S(t|\X)$ is well-defined for any $\X$ in the target domain and any $t \in [0,\tau]$. To quantify the discrepancy between the source and true target rankings, define the concordance-based dissimilarity
$$\eta=\mbb Q\left[w_{ij}I\left\{(S_{0i}-S_{0j})(\check S_i-\check S_j)<0\right\}\right].$$ 
A smaller $\eta$ indicates stronger agreement between the rankings induced by $\check S$ and $S_0$.


We first consider the case where $\xi_n \to \infty$, so that the objective is dominantly controlled by the penalty term. Since the penalty alone does not generally identify $\Lambda$ or control its magnitude, we restrict $\Lambda$ to $\mathcal L_a$, the set of non-decreasing functions satisfying $\Lambda(0) = 0$ and $\Lambda(\tau) \le a$, where $a>\Lambda_0(\tau)$ is a sufficiently large fixed constant. This restriction ensures the uniform boundedness needed for the theoretical analysis. The following theorem establishes an upper bound on the concordance-loss gap relative to the true-model benchmark.
\begin{theorem} \label{thm-case2}
Suppose that $\xi_n \to \infty$ as $n \to \infty$. Under Conditions~\ref{con1:true-param}--\ref{con6:no-tie}, 
$$
\mbb Q \phi_0(\hat \bb,\hat \Lambda)- \mbb Q\phi_0(\bb_0,\Lambda_0) \le
O_p\!\left(m^{-1/2} + \xi_n^{-1}n^{-1/2}+\eta
\right).
$$
\end{theorem}

\begin{remark}
    Theorem~\ref{thm-case2} considers a strong-borrowing regime in which the concordance-based penalty dominates the target likelihood. The term $m^{-1/2}$ can be made negligible by choosing $m$ sufficiently large, whereas $\eta$ represents the irreducible disagreement between the source and target rankings. In particular, when $m/n\to\infty$ and $\eta = o(n^{-1/2})$, CoST achieves a sharper bound of $o_p(n^{-1/2})$, compared with the target-only benchmark $O_p(n^{-1/2})$. 
\end{remark}

The following corollary strengthens Theorem~\ref{thm-case2} by establishing conditions under which CoST achieves a strictly lower concordance loss than both the true-model and target-only benchmarks. In particular, such improvement is possible when the source rankings are sufficiently accurate, even if the source and target survival probabilities differ substantially.
\begin{corollary}\label{cor:strict-improvement}
Assume that the conditions of Theorem~\ref{thm-case2} hold. Then, as $\xi_n\to\infty$ and $m\to\infty$,
\[
\mbb Q\phi_0(\hat\bb,\hat\Lambda)
-\mbb Q\phi_0(\bb_0,\Lambda_0)
\le -\delta+4M\eta
+o_p(1),
\]
where $\delta=\mbb Q\phi_0(\bb_0,\Lambda_0)-\inf_{(\bb,\Lambda)\in\mathcal B\times\mathcal L_a}
\mbb Q\phi_0(\bb,\Lambda)\ge0$, $\mathcal B$ denotes the parameter space for $\bb$, and $M<\infty$ is a positive constant defined in equation \eqref{eq:M} of the Supplementary Material. In particular, if $\limsup_{n}4M\eta<\delta$, then
\[
\pr\left[\mbb Q\phi_0(\hat\bb,\hat\Lambda)
<\min \left\{\mbb Q\phi_0(\bb_0,\Lambda_0), \mbb Q\phi_0(\hat\bb^{\mathrm{tar}},\hat\Lambda^{\mathrm{tar}})\right\}\right] \to 1.
\]
\end{corollary}

Next, we consider the limited-borrowing regime where $\xi_n \le O(1)$, so that both the target likelihood and the concordance-based penalty contribute to the estimation. The following theorem quantifies the impact of information borrowing on the concordance loss and establishes that, when the source rankings are sufficiently accurate and the borrowing strength is appropriately chosen, CoST also achieves a strictly lower loss than both the true-model and target-only benchmarks.
\begin{theorem} \label{thm-opt-xi}
Suppose that $\xi_n \le \xi^*$ for a constant $\xi^*>0$ whose existence is established in Lemma~\ref{lem:likelihood-expansion} of the Supplementary Material. Under Conditions \ref{con1:true-param}--\ref{con7:neq1}, there exists a constant $c_*>0$ such that 
$$
\mbb Q \phi_0(\hat \bb,\hat \Lambda)- \mbb Q \phi_0(\bb_0,\Lambda_0) \le -\frac12\xi_n J+c_*\xi_n^2 K + 4M\eta + O_p \left( n^{-1/2} + m^{-1/2} \right),$$
where $J$ and $K$ are defined in equations \eqref{eq:J} and \eqref{eq:K} of the Supplementary Material, respectively.
Furthermore, if $\liminf_n (\frac12\xi_n J - c_*\xi_n^2 K - 4M\eta)>0$, then
\[
\pr\left[\mbb Q\phi_0(\hat\bb,\hat\Lambda)
<\min \left\{\mbb Q\phi_0(\bb_0,\Lambda_0), \mbb Q\phi_0(\hat\bb^{\mathrm{tar}},\hat\Lambda^{\mathrm{tar}})\right\}\right] \to 1.
\]
\end{theorem}

\begin{remark}
    Theorem~\ref{thm-opt-xi} characterizes the trade-off between the benefits and costs of borrowing source ranking information, thereby providing insight into the choice of $\xi_n$. The negative linear term $-\frac12\xi_nJ$ reflects the potential reduction in concordance loss, whereas the quadratic term $c_*\xi_n^2K$ and the term $4M\eta$ account for the potential adverse effects of excessive borrowing and source-target ranking disagreement, respectively. Balancing the leading linear and quadratic terms suggests an oracle borrowing strength $\xi_n$ of order $J/K$. Since $J$ and $K$ are unknown in practice, we select $\xi_n$ by cross-validation.
\end{remark}

\section{Simulation Studies}\label{sec-simu}
We assess the predictive performance of CoST through extensive simulation studies motivated by the applications in Section~\ref{sec-moti}. The primary experiment considers transfer between distinct source and target cohorts with different covariate distributions, whereas the second adapts the design to transfer from an auxiliary endpoint observed in the same individuals.

For both studies, we conduct 500 simulation replications and evaluate prediction accuracy using an independent, uncensored validation sample of $n_v=10,000$ subjects generated from the target distribution. We consider five evaluation metrics:
\begin{itemize}
    \item[] $L_2$D: The $L_2$ distance between $\hat S(t|\X)$ and $S_0(t|\X)$ over $[0,\tau]$.
    \item[] SupAE: The supremum absolute error between $\hat S(t|\X)$ and $S_0(t|\X)$ over $[0,\tau]$.
    \item[] IBS: The integrated Brier score \citep{graf1999assessment} over $[0,\tau]$.
    \item[] RMST: The error in the estimated restricted mean survival time, defined as
$$\frac{\sum_{i=1}^{n_v} \delta_i \hat{C}^{-1}(Y_i)|Y_i-\hat{T}_i|}{\sum_{i=1}^{n_v} \delta_i \hat{C}^{-1}(Y_i)},$$
where $\hat{C}$ is the estimated censoring survival function, and $\hat{T}_i$ denotes the estimated restricted mean survival time for the $i$th subject.
    \item[] C-index: The concordance index \citep{uno2011cindex}.
\end{itemize} 
Smaller values indicate better performance for the first four metrics, whereas a larger C-index indicates better discrimination. The IBS, RMST prediction error, and C-index account for censoring through inverse probability of censoring weighting. However, since the validation samples in our simulations are uncensored, such weighting is unnecessary. We summarize the results using medians and median absolute deviations (MADs) across the 500 replications.

\subsection{Transfer Between Distinct Cohorts}\label{subsec-simu_distinct_cohorts}
For the target study, we consider two independent covariates, $X_1 \sim \mathrm{Uniform}(0,1)$ and $X_2 \sim \mathrm{Bernoulli}(0.5)$. Failure times are drawn from a Cox proportional hazards model with cumulative hazard
$$\Lambda(t|\X) = t\exp (0.5X_1-0.5X_2).$$
The target sample size is $n=100$, with a study duration of $\tau = 3$. Independent censoring times are generated from an exponential distribution, with an event rate of approximately 35\%.

The source study contains $N = 500$ subjects and its study duration is $\tau_s = 5$. To introduce covariate shift, we generate source covariates from $X_1 \sim \mathrm{Beta}(3,2)$ and $X_2 \sim \mathrm{Bernoulli}(0.6)$. We examine four scenarios with distinct source models:
\begin{itemize}
    \item[] Scenario 1: The source model coincides with the target model.
    \item[] Scenario 2: The source model is a proportional odds (PO) model with $$\Lambda^s(t|\X)  = \log\{1+3.5t\exp(0.5X_1-0.5X_2)\},$$ 
    which is a monotone transformation of the target cumulative hazard function.
    \item[] Scenario 3: The source model is a PO model with $$\Lambda^s(t|\X)  = \log\{1+3.5t\exp(1.5X_1-0.5X_2)\}.$$ 
    \item[] Scenario 4: The source model is an accelerated failure time model $$\log T =-1.5X_1+0.5X_2 + W + N(0,1^2),$$
where $W$ is a random variable with survival function $(1 + 3.5e^w)^{-1}$. 
\end{itemize}

Scenarios 1 and 2 consider perfect agreement between the source and target survival rankings, whereas Scenarios 3 and 4 examine robustness to imperfect source rankings. In particular, the source model in Scenario 4 falls outside the logarithmic transformation model family used for target estimation. Independent censoring times are generated from exponential distributions, yielding source event rates of approximately 80\%.

We compare CoST with the target-only method, a combined method that pools individual-level target and source data, TransCox \citep{lizy2023accommodating}, and CoxTL \citep{lu2025adaptive}. For CoST, target-only, and combined methods, we fit logarithmic transformation models with transformation function $G(x)=r^{-1}\log(1+rx)$, where the optimal value of $r$ is determined by the Akaike information criterion (AIC). The source predictor $\check S(t|\X)$ used by CoST is obtained by fitting the same model class to the source data. Following their original implementations, both TransCox and CoxTL fit Cox models to the target and source data, with tuning parameters selected via Bayesian information criterion (BIC) and five-fold cross-validation, respectively. 

Table \ref{tab:S1} summarizes the results. In Scenario 1, the combined method performs best, benefiting from pooling individual-level data under identical source and target models. However, its performance deteriorates sharply as source quality degrades in Scenarios 2--4, revealing its sensitivity to distributional heterogeneity. TransCox and CoxTL offer only modest improvements over the target-only method, with TransCox performing worse on several metrics in Scenarios 3 and 4. In contrast, CoST demonstrates robust performance across all scenarios. In Scenario 1, CoST outperforms the target-only method and transfer learning competitors. In Scenario 2, where the source and target survival distributions differ but their rankings remain concordant, CoST maintains strong performance and ranks first on most metrics. Even in Scenarios 3--4, where source rankings are imperfect, CoST still offers superior results compared to the other methods. Moreover, CoST consistently exhibits smaller median absolute deviations than the target-only method across all scenarios and metrics. These results demonstrate the effectiveness of concordance-based borrowing to improve survival prediction while mitigating negative transfer under source-target heterogeneity.
\begin{table}[htbp]
\centering
\small
\caption{Prediction performance in the simulation of cohort transfer under Scenarios 1--4. Medians (MADs) across 500 replicates are reported.}
\label{tab:S1}
\resizebox{\textwidth}{!}{%
\begin{tabular}{llccccc}
\toprule
\textbf{Scenario} & \textbf{Metric} & \textbf{CoST} & \textbf{Target-only} & \textbf{Combined} & \textbf{TransCox} & \textbf{CoxTL} \\
\hline
\multirow{5}{*}{1}
& $L_2$D & 0.181 (0.052) & 0.221 (0.092) & \textbf{0.048 (0.018)} & 0.213 (0.098) & 0.191 (0.090) \\
& SupAE & 0.190 (0.055) & 0.198 (0.072) & \textbf{0.041 (0.011)} & 0.199 (0.080) & 0.195 (0.074) \\
& IBS & 0.160 (0.006) & 0.165 (0.013) & \textbf{0.150 (0.001)} & 0.164 (0.012) & 0.162 (0.011) \\
& RMST  & 0.676 (0.029) & 0.727 (0.070) & \textbf{0.674 (0.009)} & 0.738 (0.061) & 0.716 (0.067) \\
& C-index & 0.578 (0.008) & 0.576 (0.011) & \textbf{0.580 (0.004)} & 0.579 (0.006) & 0.579 (0.005) \\

\hline
\multirow{5}{*}{2}
& $L_2$D & \textbf{0.184 (0.053)} & 0.221 (0.092) & 0.197 (0.017) & 0.217 (0.086) & 0.192 (0.088) \\
& SupAE & \textbf{0.185 (0.049)} & 0.198 (0.072) & 0.220 (0.020) & 0.207 (0.075) & 0.196 (0.070) \\
& IBS & \textbf{0.161 (0.007)} & 0.165 (0.013) & 0.162 (0.003) & 0.165 (0.011) & 0.162 (0.010) \\
& RMST  & 0.684 (0.033) & 0.727 (0.070) & \textbf{0.651 (0.007)} & 0.746 (0.064) & 0.721 (0.068) \\
& C-index & 0.578 (0.008) & 0.576 (0.011) & 0.578 (0.007) & \textbf{0.579 (0.007)} & 0.578 (0.007) \\

\hline
\multirow{5}{*}{3}
& $L_2$D & \textbf{0.192 (0.061)} & 0.221 (0.092) & 0.291 (0.017) & 0.226 (0.095) & 0.198 (0.091) \\
& SupAE & \textbf{0.185 (0.051)} & 0.198 (0.072) & 0.315 (0.020) & 0.211 (0.078) & 0.195 (0.070) \\
& IBS & \textbf{0.161 (0.008)} & 0.165 (0.013) & 0.177 (0.004) & 0.166 (0.014) & 0.162 (0.011) \\
& RMST  & 0.690 (0.038) & 0.727 (0.070) & \textbf{0.660 (0.008)} & 0.743 (0.066) & 0.721 (0.070) \\
& C-index & \textbf{0.576 (0.009)} & \textbf{0.576 (0.011)} & 0.565 (0.010) & \textbf{0.576 (0.009)} & 0.575 (0.010) \\

\hline
\multirow{5}{*}{4}
& $L_2$D & \textbf{0.188 (0.060)} & 0.221 (0.092) & 0.267 (0.016) & 0.231 (0.090) & 0.200 (0.089) \\
& SupAE & \textbf{0.187 (0.050)} & 0.198 (0.072) & 0.303 (0.019) & 0.216 (0.072) & 0.197 (0.071) \\
& IBS & \textbf{0.161 (0.008)} & 0.165 (0.013) & 0.173 (0.003) & 0.167 (0.013) & 0.162 (0.010) \\
& RMST & 0.691 (0.037) & 0.727 (0.070) & \textbf{0.656 (0.008)} & 0.755 (0.068) & 0.724 (0.070) \\
& C-index & \textbf{0.576 (0.009)} & \textbf{0.576 (0.011)} & 0.565 (0.009) & \textbf{0.576 (0.010)} & 0.574 (0.011) \\
\bottomrule
\end{tabular}%
}
\end{table}

\subsection{Transfer Between Endpoints}\label{subsec-simu_endpoints}

We next consider transfer from an auxiliary endpoint to a primary endpoint observed in the same individuals, motivated by the TCGA-SKCM application. The simulation follows the preceding design except that the two endpoints share a subject-specific random effect to induce within-subject dependence.

Specifically, let $b \sim N(0, 0.7^2)$. Conditional on $(\X, b)$, the target endpoint follows a Cox model with cumulative hazard
$$\Lambda(t|\X, b) = t^{0.8}\exp (0.5X_1-0.5X_2+b).$$
The study ends at $\tau = 5$, and the target event rate is approximately 40\%.
The four source scenarios are constructed using the same transformations and parameter perturbations as in the first simulation, with the shared random effect incorporated to induce dependence between endpoints. Thus, Scenarios 1 and 2 preserve perfect agreement between source and target rankings, whereas Scenarios 3 and 4 introduce ranking discrepancies. The auxiliary endpoint has an event rate of approximately 80\%.
 
Because the two endpoints differ, pooling their observations as though they were the same outcome is inappropriate. We therefore replace the combined method by the time-to-first-event (TTFE) method and the joint modeling method for multiple types of events \citep{zeng2007}. The remaining comparison methods and model-fitting procedures are the same as in the first simulation.

Table \ref{tab:S2} presents the results for endpoint transfer. TTFE achieves the smallest RMST prediction error across all scenarios but performs substantially worse in survival function estimation under source-target heterogeneity, particularly in Scenarios 2--4. Joint modeling, CoxTL, and TransCox provide only limited improvements over the target-only method, with some performing worse on several metrics. In contrast, CoST achieves the best performance on most metrics across all four scenarios, demonstrating robust improvements in survival prediction even when source and target rankings are imperfect. These findings further highlight the advantage of concordance-based borrowing when auxiliary endpoints provide useful prognostic rankings despite substantial differences in survival distributions.
\begin{table}[htbp]
\caption{Prediction performance in the simulation of endpoint transfer under Scenarios 1--4. Medians (MADs) across 500 replicates are reported.}
\label{tab:S2}
\centering
\resizebox{\textwidth}{!}{%
\begin{tabular}{llcccccc}
\toprule
\textbf{Scenario} & \textbf{Metric} & \textbf{CoST} & \textbf{Target-only} & \textbf{TTFE} & \textbf{Joint modeling} & \textbf{TransCox} & \textbf{CoxTL}\\
\hline

\multirow{5}{*}{1}
& $L_2$D
& \textbf{0.239 (0.060)} & 0.317 (0.145) & 0.289 (0.052) & 0.313 (0.146) & 0.337 (0.153) & 0.303 (0.141) \\

& SupAE
& \textbf{0.198 (0.049)} & 0.211 (0.076) & 0.214 (0.042) & 0.212 (0.072) & 0.221 (0.088) & 0.208 (0.076) \\

& IBS
& \textbf{0.162 (0.006)} & 0.170 (0.017) & 0.167 (0.006) & 0.169 (0.017) & 0.172 (0.019) & 0.167 (0.014) \\

& RMST
& 1.164 (0.083) & 1.371 (0.204) & \textbf{1.059 (0.017)} & 1.372 (0.203) & 1.408 (0.199) & 1.356 (0.207) \\

& C-index
& \textbf{0.564 (0.008)} & 0.561 (0.012) & 0.563 (0.010) & 0.562 (0.011) & \textbf{0.564 (0.008)} & \textbf{0.564 (0.007)} \\
\hline

\multirow{5}{*}{2}
& $L_2$D
& \textbf{0.244 (0.062)} & 0.317 (0.145) & 0.420 (0.044) & 0.313 (0.148) & 0.350 (0.145) & 0.291 (0.136) \\

& SupAE
& \textbf{0.202 (0.046)} & 0.211 (0.076) & 0.358 (0.043) & 0.210 (0.072) & 0.226 (0.076) & 0.209 (0.077) \\

& IBS
& \textbf{0.162 (0.006)} & 0.170 (0.017) & 0.185 (0.008) & 0.169 (0.016) & 0.174 (0.019) & 0.166 (0.014) \\

& RMST
& 1.170 (0.084) & 1.371 (0.204) & \textbf{1.067 (0.018)} & 1.368 (0.199) & 1.434 (0.181) & 1.358 (0.212) \\

& C-index
& \textbf{0.563 (0.010)} & 0.561 (0.012) & 0.561 (0.012) & 0.561 (0.012) & 0.562 (0.010) & \textbf{0.563 (0.009)} \\
\hline

\multirow{5}{*}{3}
& $L_2$D
& \textbf{0.259 (0.075)} & 0.317 (0.145) & 0.490 (0.036) & 0.312 (0.148) & 0.358 (0.139) & 0.308 (0.137) \\

& SupAE
& \textbf{0.193 (0.044)} & 0.211 (0.076) & 0.435 (0.041) & 0.210 (0.071) & 0.230 (0.079) & 0.208 (0.076) \\

& IBS
& \textbf{0.163 (0.008)} & 0.170 (0.017) & 0.198 (0.007) & 0.169 (0.017) & 0.176 (0.019) & 0.169 (0.016) \\

& RMST
& 1.205 (0.098) & 1.371 (0.204) & \textbf{1.091 (0.024)} & 1.370 (0.206) & 1.433 (0.176) & 1.365 (0.208) \\

& C-index
& \textbf{0.561 (0.011)} & \textbf{0.561 (0.012)} & 0.558 (0.012) & \textbf{0.561 (0.012)} & \textbf{0.561 (0.010)} & \textbf{0.561 (0.011)} \\
\hline

\multirow{5}{*}{4}
& $L_2$D
& \textbf{0.258 (0.076)} & 0.317 (0.145) & 0.471 (0.041) & 0.316 (0.152) & 0.358 (0.145) & 0.307 (0.145) \\

& SupAE
& \textbf{0.195 (0.045)} & 0.211 (0.076) & 0.429 (0.044) & 0.213 (0.078) & 0.229 (0.082) & 0.210 (0.078) \\

& IBS
& \textbf{0.163 (0.008)} & 0.170 (0.017) & 0.194 (0.008) & 0.170 (0.018) & 0.176 (0.020) & 0.169 (0.016) \\

& RMST
& 1.202 (0.110) & 1.371 (0.204) & \textbf{1.082 (0.024)} & 1.361 (0.211) & 1.430 (0.179) & 1.359 (0.204) \\

& C-index
& 0.562 (0.009) & 0.561 (0.012) & 0.559 (0.013) & 0.561 (0.012) & \textbf{0.563 (0.009)} & 0.562 (0.010) \\

\bottomrule
\end{tabular}%
}
\end{table}

\section{Application}\label{sec-app}

The Cancer Genome Atlas (TCGA) is a large-scale cancer genomics project that provides comprehensive molecular and clinical data across 33 cancer types. 
We apply CoST to the two TCGA-based survival prediction problems introduced in Section~\ref{sec-moti}, involving cohort transfer and endpoint transfer, respectively. Clinical outcomes are obtained from the TCGA Pan-Cancer Clinical Data Resource \citep{liu2018integrated}, and genomic information is summarized using principal components (PCs) of the processed mRNA expression data. Transformation model selection and tuning procedures follow those described in Section~\ref{sec-simu}. We evaluate prediction performance on held-out target observations using the IBS, RMST, and C-index metrics defined in Section~\ref{sec-simu}.

\subsection{Cohort Transfer from TCGA-KIRC to TCGA-KIRP}\label{subsec-kirp}

We first consider OS prediction in TCGA-KIRP using TCGA-KIRC as the source cohort. Although both cohorts involve renal cell carcinoma, they represent distinct histological subtypes and have different survival distributions, as shown in Figure~\figsubref{fig:km}{fig:km-kirpkirc}. After excluding patients with missing information, the target and source cohorts contain 257 and 531 patients, respectively. The clinical covariates include age at diagnosis, gender, and tumor stage, with tumor stage dichotomized into early (I/II) and advanced (III/IV). Genomic covariates are represented by the first ten PCs of the mRNA expression data.

Supplementary Table~\ref{tab:cov2} summarizes the clinical characteristics of the two cohorts. Their age distributions are similar, whereas KIRC has higher proportions of female patients and patients with advanced-stage disease than KIRP. The observed death proportions are 15\% and 33\% in KIRP and KIRC, respectively. The corresponding median follow-up times are 2.03 and 3.29 years, while the maximum follow-up times are 16.22 and 12.42 years. Thus, despite its longer maximum follow-up, KIRP has shorter median follow-up and substantially fewer observed deaths, highlighting the limited survival information available in the target cohort.

We compare CoST with the target-only, combined, TransCox, and CoxTL methods, as in Section~\ref{subsec-simu_distinct_cohorts}. The KIRP cohort is randomly split into training and validation subsets in a 9:1 ratio, and this procedure is repeated 200 times. Table~\ref{tab:results kidney} summarizes the prediction results. CoST achieves the smallest RMST prediction error and the highest C-index, while its IBS is close to the lowest value achieved by the combined method, despite not requiring individual-level source data. These results suggest that even when heterogeneity between source and target survival distributions limits the effectiveness of existing transfer learning methods, leveraging source ranking information can still improve target survival prediction.

\begin{table}[ht]
\caption{Prediction performance in the TCGA-KIRP application using TCGA-KIRC as the source cohort. Medians (MADs) over 200 random splits are reported.}
\label{tab:results kidney}
\centering
\resizebox{\textwidth}{!}{%
\begin{tabular}{lccccc}
\toprule
Metric & CoST & Target-only & Combined & TransCox & CoxTL \\
\midrule
IBS & 0.107 (0.080) & 0.117 (0.096) & \textbf{0.104 (0.065)} & 0.123 (0.109) & 0.115 (0.100) \\
RMST & \textbf{5.180 (2.079)} & 5.671 (1.933) & 5.505 (1.506) & 5.611 (1.988) & 5.631 (1.964) \\
C-index & \textbf{0.888 (0.086)} & 0.883 (0.093) & 0.847 (0.098) & 0.881 (0.092) & 0.878 (0.101) \\
\bottomrule
\end{tabular}%
}
\end{table}

To illustrate the resulting predictions, we consider two representative KIRP patient profiles, one with an early-stage tumor and the other with an advanced-stage tumor, with all other covariates fixed at their median values in the target cohort. Supplementary Figure~\ref{fig:predictG} compares the predicted survival curves across methods. All methods predict substantially lower survival probabilities for the advanced-stage patient than for the early-stage patient. The combined method consistently yields the lowest survival probabilities, whereas CoST produces intermediate predictions, generally lower than those of the target-only, TransCox, and CoxTL methods but higher than those of the combined method. These differences illustrate how concordance-based borrowing can influence individual survival predictions without simply reproducing those obtained by pooling the two cohorts.

\subsection{Endpoint Transfer in TCGA-SKCM}\label{subsec-skcm}

We next consider OS prediction in TCGA-SKCM using PFI as an auxiliary endpoint. PFI is defined as the time from initial diagnosis to disease progression, recurrence, metastasis, a new primary tumor, or death with tumor \citep{liu2018integrated}. Unlike the preceding application, the target and auxiliary endpoints are observed in the same individuals and thus share the same covariates.

The analysis is restricted to tissue-source sites ``D3'', ``FR'', and ``WE''. After excluding patients with missing covariate information, the cohort contains 99 patients, of whom 35 experienced an OS event and 81 experienced a PFI event. The covariates include age at diagnosis, tumor stage (early: 0/I/II; advanced: III/IV), and the first five PCs of the mRNA expression data. The median age is 55 years (Q1, 43; Q3, 67.5), and 42 patients (42.4\%) have early-stage tumors. The median follow-up times are 4.69 and 1.78 years for OS and PFI, respectively, with corresponding maximum follow-up times of 20.10 and 17.25 years. As shown in Figure~\figsubref{fig:km}{fig:km-skcm}, the two endpoints have substantially different survival distributions. Thus, although PFI provides richer event information, directly combining the two endpoints or applying existing transfer learning methods that rely on distributional similarity would be inappropriate.

We consider the same competing methods as in Section~\ref{subsec-simu_endpoints}. The data are randomly divided into training and validation subsets in a 1:1 ratio, and the procedure is repeated 100 times. Table~\ref{tab:app skcm} summarizes the prediction results for all six methods. Consistent with the simulation findings, TTFE performs substantially worse than the target-only method in terms of IBS and C-index, despite achieving the smallest RMST prediction error. In contrast, CoST achieves the lowest IBS and the highest C-index, while also reducing RMST prediction error relative to the target-only, joint modeling, TransCox, and CoxTL methods. These findings highlight the benefit of borrowing prognostic rankings from a more frequently observed auxiliary endpoint to improve survival prediction for the target endpoint.

\begin{table}[ht]
\centering
\caption{Prediction performance in the TCGA-SKCM application using PFI to assist OS prediction. Medians (MADs) over 100 random splits are reported.}
\label{tab:app skcm}
\resizebox{\textwidth}{!}{%
\begin{tabular}{@{}lcccccc@{}}
\toprule
Metric & CoST & Target-only & TTFE & Joint modeling & TransCox & CoxTL \\
\midrule
IBS & \textbf{0.155 (0.030)} & 0.176 (0.044) & 0.287 (0.062) & 0.169 (0.038) & 0.173 (0.040) & 0.156 (0.028) \\
RMST & 4.941 (1.189) & 5.872 (1.295) & \textbf{3.742 (0.651)} & 5.609 (1.245) & 5.999 (1.345) & 5.506 (1.124) \\
C-index & \textbf{0.643 (0.060)} & 0.628 (0.050) & 0.617 (0.058) & 0.626 (0.055) & 0.635 (0.052) & 0.631 (0.058) \\
\bottomrule
\end{tabular}%
}
\end{table}

Finally, Supplementary Figure~\ref{fig:predict} illustrates survival predictions for two representative new patients with early- and advanced-stage tumors, respectively, holding all remaining covariates at their median values in the SKCM cohort. TTFE produces substantially lower survival probabilities for both profiles and less separation between the two stages than the other methods, possibly because its predictions are dominated by the PFI endpoint, which may be less strongly associated with tumor stage than OS. In contrast, CoST yields predictions broadly comparable to those of the other methods for early-stage patients but lower survival probabilities for advanced-stage patients, suggesting that borrowing PFI ranking information enhances risk differentiation. Meanwhile, CoxTL and TransCox produce survival curves close to those of the target-only method, suggesting limited effective information transfer due to violations of their underlying source-target similarity assumptions.

\section{Discussion}\label{sec-disc}
In this paper, we propose a novel concordance-based survival transfer (CoST) approach that leverages source survival rankings to improve survival prediction in the target population. Unlike existing methods that rely on strong distributional or prediction similarity assumptions, CoST requires only concordance between source and target survival rankings, thus allowing effective information borrowing even when source predictions are substantially biased for the target population. We establish theoretical guarantees showing that CoST can achieve a strictly lower concordance loss than the true-model and target-only benchmarks under suitable conditions on the borrowing strength and source-target ranking agreement. Simulation studies and TCGA applications further demonstrate the robustness and superior predictive performance of CoST compared with existing methods. 

The proposed framework has potential applications well beyond the TCGA studies considered here. For example, CoST may facilitate information borrowing across healthcare institutions with different patient populations, between historical and contemporary cohorts with evolving treatment practices, or from large disease registries to smaller clinical studies, even when individual-level source data are inaccessible. It may also leverage predictions from proprietary AI-based platforms without requiring access to their underlying training data. Another promising application is transfer between related clinical endpoints, such as infection and hospitalization in infectious diseases, hospitalization and mortality in cardiovascular diseases, or disease progression and kidney failure in chronic kidney disease. In these settings, source and target survival distributions may differ substantially, while source predictors may still retain useful prognostic ranking information.

Several extensions of the proposed framework warrant further investigation. First, CoST can be extended to accommodate multiple sources by aggregating their pairwise rankings and incorporating the resulting rankings into a concordance-based penalty, with pair weights reflecting the strength of the aggregated ranking information. Such an extension would be particularly useful when predictions are available from multiple AI models or auxiliary endpoints. Second, the framework may be adapted to other censoring mechanisms and survival models by modifying the target likelihood and, where necessary, the concordance penalty. Finally, the principle of borrowing relative ranking information rather than absolute predictions may inspire extensions to other nonparametric and semiparametric problems beyond survival analysis, such as nonparametric regression, longitudinal and functional regression, and conditional distribution estimation. 

\section*{Acknowledgment}
This research was supported by the Hong Kong Research Grant Council grant 27303624.

\begin{center}

{\large\bf SUPPLEMENTARY MATERIAL}

\end{center}

The Supplementary Material contains proofs of the theorems in Section~\ref{sec-theory} and additional tables and figures.

  \bibliography{bibliography.bib}

\end{document}